\documentclass[]{optica-article}

\journal{opticajournal} % for journals or Optica Open
\articletype{Research Article}

\usepackage{amsmath,mathtools}
\usepackage{graphicx}
\usepackage{booktabs}
\usepackage{array}
\usepackage{bm}
\usepackage{tikz}
\usetikzlibrary{arrows.meta,calc,positioning}
\usepackage{hyperref}
\usepackage{xspace}
\usepackage{scalerel}
\usepackage{stackengine}
\stackMath
\usepackage{accents}

\graphicspath{{figure/}{figures/}{/}}

\newcommand{\figplaceholder}[2]{%
\IfFileExists{#1}{\includegraphics[width=\linewidth]{#1}}{%
\fbox{\parbox[c][4.0cm][c]{0.94\linewidth}{\centering\textbf{Figure placeholder}\\[2mm]#2\\[1mm]\texttt{#1}}}}}

\begin{document}

\title{
Coherent Doppler-Induced Spectral Reshaping of Collimated Blue Light in Rubidium
}

\author{Areg Kocharyan,\authormark{1} Sarah Jade Ashby,\authormark{1} and Mikayel Khanbekyan,\authormark{1, $\star$}}
\address{
    \authormark{1} Institute for Physical Research, Ashtarak, 0203, Armenia\\
    \authormark{$\star$} khanbekyan@gmail.com
}

\begin{abstract*}
We report a mechanism by which the spectral topology of collimated blue light generated by resonant four-wave mixing in thermal rubidium vapor can change with pump strength. In two independent pump-power scans, the 420-nm spectrum evolves reproducibly from a weak or single response to three resolved features and, at higher drive, to spectra dominated by outer peaks. 
A four-level density-matrix model shows that coherent Doppler-class interference can reshape the spectrum, in particular by creating additional spectral peak in the case of an absent corresponding stationary-atom dressed resonances.
The additional central structure disappears in the stationary-atom response, in the incoherent velocity sum, when the velocity range is restricted, and when the velocity-dependent phase is randomized. 
The results establish coherent Doppler-class interference as a sufficient mechanism for topology changes in a generated nonlinear field and identify the CBL spectrum as a phase-sensitive probe of velocity-selective coherence.
An effective local model captures the principal power-dependent restructuring in one experimental scan, consistently with the proposed mechanism.
At larger pump couplings coherent Doppler averaging reduces the lower-pump Rabi frequency required for the formation of an additional inner spectral maximum.
%MK
Using an effective local four-level model we reproduce the principal power-dependent spectral structure observed experimentally, 
consistent with the proposed interference mechanism.
\end{abstract*}

\section{Introduction}

The Autler--Townes (AT) effect is a canonical signature of coherent light--matter interaction: a sufficiently strong coupling field dresses a transition and produces a doublet in a weakly probed response \cite{AutlerTownes1955,GrayStroud1978}. The Mollow triplet is a related but physically distinct resonance-fluorescence phenomenon of a driven two-level system \cite{Mollow1969}. A three-peak spectrum in a generated nonlinear field need not correspond to three dressed-state resonances; it may instead arise from interference between coherent nonlinear amplitudes. In a four-wave-mixing (FWM) process, the detected quantity is a macroscopic radiated field, and its spectrum depends on the phase of the nonlinear polarization accumulated over the contributing atoms and interaction volume \cite{Boyd1981,Zuo2007}. 
The distinction between internal dynamics and the emitted field can be important. For example it was shown that the efficiency and temporal mode of a cavity-emitted single photon are determined jointly by coherent atom--cavity evolution and coupling to the output continuum \cite{Khanbekyan2008,Khanbekyan2017}. The study of bimodal cavities further demonstrated unconventional normal-mode coupling and a Rabi-resonance regime in which coherent intermode dynamics changes the structure of the output spectrum \cite{Khanbekyan2015,Khanbekyan2018}. Although these works concern a different physical platform, cavity QED, they support the general point that the topology of a measured radiation spectrum need not be a direct copy of a bare-atom or stationary-atom response.

Collimated blue light (CBL) near 420 nm, generated by resonant four-wave mixing in rubidium, is a useful platform for separating these concepts. Two near-resonant fields around 780 and 776~nm drive the ladder $5S_{1/2}\rightarrow5P_{3/2}\rightarrow5D_{5/2}$, while the radiative/nonlinear cycle proceeds through $6P_{3/2}$, producing a field near 5.23~$\mu$m and directional radiation near 420~nm \cite{Akulshin2009,Lopez2017}. 
Early work by Akulshin and co-workers established the phase-matched generation of CBL in rubidium vapor and emphasized the roles of velocity-selective excitation and propagation through the resonant medium \cite{Akulshin2009}. Subsequent experiments showed that selecting the participating atomic velocity groups can strongly enhance the blue output \cite{Akulshin2012Enhancement}, and characterized its absolute frequency and tunability \cite{Akulshin2012Frequency}. Measurements of the directional 5.23-$\mu$m emission clarified the connection between population inversion, the internally generated infrared field, and the blue FWM channel \cite{Akulshin2014Directional}; infrared seeding was later shown to alter both the efficiency and the spectral character of the up-conversion process \cite{Akulshin2017Parametric}.
The generated blue field therefore does not simply reflect the populations of the involved atomic levels, but it can be regarded as a phase-sensitive nonlinear observable whose amplitude depends on detuning, pump intensity, polarization, phase matching, and propagation through the vapor.
Consequently, the peaks of a CBL spectrum cannot be interpreted as a direct signature of dressed-state structure without understanding these coupled effects.

In Ref.~\cite{Zuo2007} interference between nonlinear polarizations from different velocity groups in dressed FWM with an additional dressing field was shown. Recently, a study of Doppler-broadened FWM demonstrated that a Doppler-averaged FWM doublet can remain visible even after the corresponding fluorescence doublet is no longer resolved~\cite{Souza2022}. It established the importance of field-level averaging: the complex coherence---rather than the intensity---must be integrated over velocity classes. Doppler broadening thus acts not only as a passive convolution kernel, but also as a phase-sensitive mechanism that can actively reshape nonlinear spectra.
In contrast, Moreno, de Almeida, and Vianna \cite{Moreno2019} explored interference between distinct excitation pathways driven by a cw laser and a 1-GHz frequency comb, observing a narrow resonance on an AT doublet when both pathways matched the same velocity group. While that work illustrates interference-induced CBL structure, the mechanism studied here is fundamentally different: using a minimal model with a single cw ladder FWM cycle, we demonstrate that the phase-sensitive Doppler integral itself is sufficient to modify the spectral topology.

Additional blue components can also arise from internal atomic structure and saturation. Brekke and Swan observed two blue components separated by $116\pm4$~MHz in $^{87}$Rb and attributed the secondary component to an alternate hyperfine FWM pathway that becomes important as the primary pathway saturates \cite{BrekkeSwan2019}. Their work also emphasized absorption and power broadening. This is directly relevant to the present experiment because an extra or central feature cannot be assigned uniquely to velocity-class interference until alternate hyperfine pathways, optical pumping, and propagation are controlled.

In general, the literature identifies several routes to multicomponent blue spectra: dressed-state splitting, interference between distinct excitation pathways, alternate hyperfine cycles exposed by saturation, and coherent summation over Doppler classes. However, it has still remained unclear whether the last mechanism alone can change the number of peaks in a single-cw-cycle FWM spectrum. 
In the present work we explore the mechanisms governing spectral topology in a minimal Doppler-broadened four-level model.
%, with the aim of establishing the sufficiency of this mechanism rather than identifying it uniquely in the experiment. 
We follow the calculated change from a single peak to three peaks and then toward spectra dominated by the outer peaks, establish the role of organized velocity-class phases through stationary-atom, incoherent-sum, restricted-velocity, and phase-destroyed comparisons, and test whether the multipeak structure persists when the optical fields are propagated self-consistently. 
In addition, we present experimental pump-power scans illustrating related spectral changes and compare the observed spectral structural change with an effective  model that describes the formation of additional peaks through coherent summation of contributions from different Doppler classes.

The central result is that coherent Doppler-class interference can change the topology of a generated four-wave-mixing spectrum---creating or suppressing peaks---even when no corresponding three-resonance structure exists in the stationary-atom response.

The paper is organized as follows. Section~2 describes the experimental arrangement and the two pump-power scans. Section~3 introduces the four-level model and the coherent, incoherent, stationary-atom, fluorescence, and velocity-resolved observables. Section~4 presents the calculated spectral topology, identifies its velocity-phase mechanism, examines the effect of self-consistent propagation, and compares the model with the experiment. Section~5 summarizes the physical conclusions, the scope of the present comparison, and the extensions required for a quantitative multilevel description. The Hamiltonian, density-matrix equations, propagation equations, and power-to-Rabi conversion are given in the Appendices, while numerical implementation and convergence tests are provided in Supplement 1.

%%%%%%%%%%%%%%%%%%%%%%%%%%%%%%%%%%%%%%%%%%%%%%%%
\section{Experimental system and data reduction}

\begin{figure*}[t]
	\centering
	\begin{minipage}[c]{0.36\textwidth}
		\centering
%		\textbf{(a)}\\[1mm]
		\includegraphics[width=\linewidth]{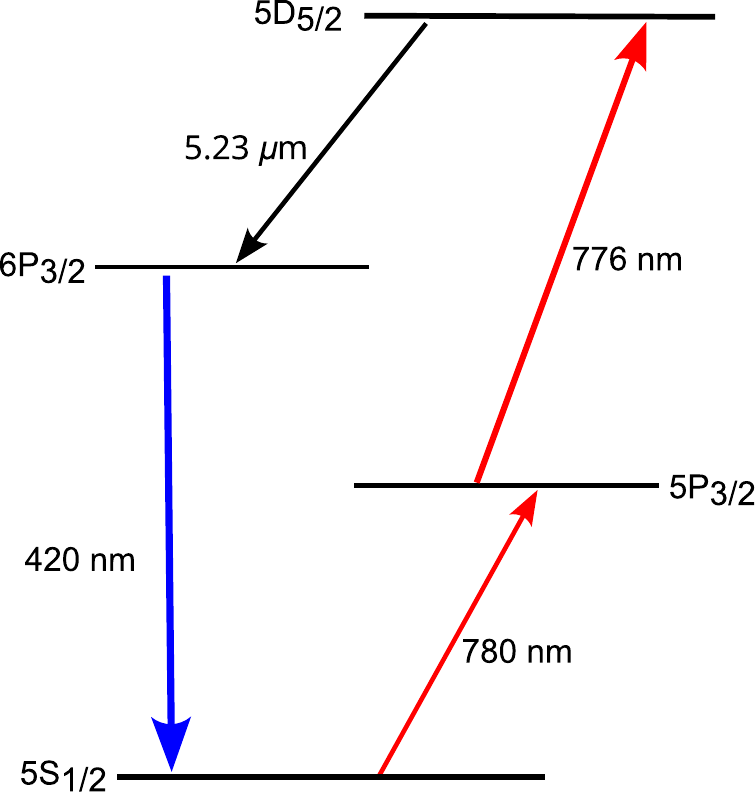}
	\end{minipage}
	\qquad
	%\hfill
	\begin{minipage}[c]{0.45\textwidth}
		\centering
%		\textbf{(b)}\\[1mm]
		\includegraphics[width=\linewidth]{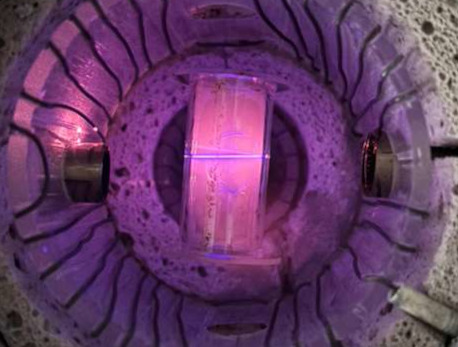}
	\end{minipage}
	\caption{Level scheme for coherent blue-light generation in rubidium.
		The 780-nm and 776-nm fields excite the
		$5S_{1/2}\rightarrow5P_{3/2}\rightarrow5D_{5/2}$ ladder, and the
		four-wave-mixing cycle generates directional 420-nm radiation.
		Photograph of the heated rubidium-vapor cell assembly used in the experiment.}
	\label{fig:levels_photo}
\end{figure*}

The relevant four-wave-mixing level scheme and the heated vapor-cell assembly
used in the experiment are shown in Fig.~\ref{fig:levels_photo}.

\subsection{Optical arrangement}
\begin{figure*}[t]
	\centering
		\includegraphics[width=0.95\linewidth,keepaspectratio]{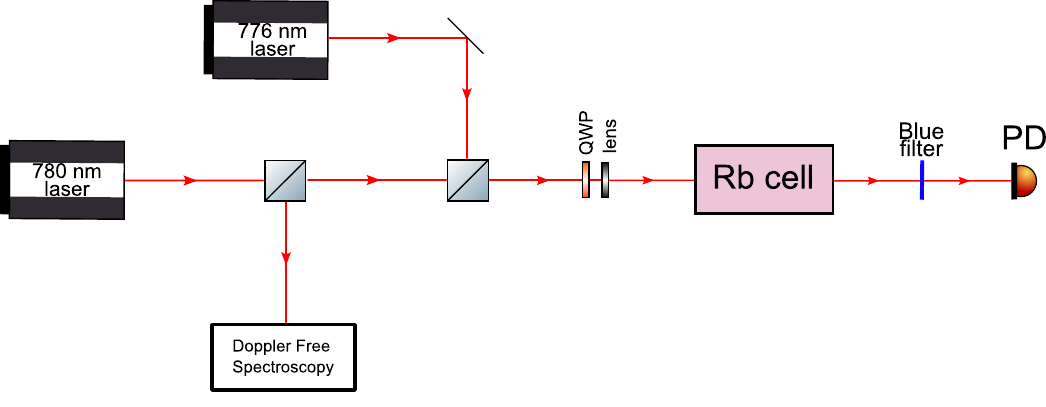}
	\caption{
		Experimental arrangement for the CBL spectral measurements.
		The 780-nm laser is frequency stabilized using Doppler-free spectroscopy,
		while the 776-nm laser is scanned across the upper transition.
		The two pump fields are combined and their polarization is prepared using
		a quarter-wave plate before being focused into the heated
		rubidium-vapor cell with a 150-mm-focal-length lens.
		The generated directional 420-nm light is isolated from the pump fields
		with a blue optical filter and detected with a photodetector.
	}
	\label{fig:experimental_setup}
	
\end{figure*}

The optical arrangement used for the CBL spectral measurements is shown in
Fig.~\ref{fig:experimental_setup}.
The experiment uses a thermal natural-rubidium vapor cell, without buffer gas or wall coating, driven by two continuous-wave lasers near 780 and 776~nm. The pump beams are combined and focused with a 150-mm-focal-length lens before entering through the curved glass walls of the cylindrical cell, perpendicular to its axis. The effective vapor interaction length is approximately 1~cm. The 780-nm laser is stabilized to the central crossover peak of the Doppler-free saturated-absorption spectrum, located approximately 92~MHz below the cycling transition. The 776-nm frequency is scanned from lower to higher frequency across the upper ladder transition; reversing the scan direction produced no observable change in the spectral structure. The two pump fields are prepared in right-co-circular polarization, and the cell temperature was approximately $130^\circ$C at the tail and $140^\circ$C at the body (further experimental details can be found in Ref.~\cite{Ashby2026Intracell}).

%MK
Beam-profile measurements give principal $4\sigma$ diameters near the nominal central plane of approximately $355\times441~\mu$m (780~nm) and $170\times229~\mu$m (776~nm). These intensity-weighted second-moment diameters coincide with the full $1/e^2$ intensity diameters for Gaussian beam profiles. Deviations from Gaussian beam profiles, refraction at the curved cell interfaces, and uncertainties in the spatial overlap of the pump beams prevent an accurate determination of the intracell coupling strengths. For the constant-$P_{780}$ series, the measured 780-nm power decreased from approximately 22.8~mW before the cell to 2.8~mW after the cell.

The directional 420-nm field is separated from the pumps with a 10-nm-bandwidth blue filter and is detected by a house-made OPT101-based photodetector with a nominal electronic bandwidth of approximately 14~kHz. The detector was operated below saturation for all spectra reported here.

Two systematic power series are analyzed. In the first, $P_{780}=22.8$~mW is held fixed and $P_{776}$ is varied from 0.10 to 1.00~mW. In the second, $P_{776}=9.5$~mW is held fixed and $P_{780}$ is varied from 2.50 to 8.00~mW. Each displayed spectrum corresponds to a single scan of the 776-nm laser. These two independent power series, together with the scan-direction check described above, are used below to establish the reproducibility of the observed spectral changes.

\section{Four-level model and numerical observables}
\subsection{Steady-state model}
%MK
In the present experiment natural rubidium was used, whereas the model uses the $^{85}$Rb mass and a scalar four-level cycle without resolved hyperfine or Zeeman sublevels. 
%Contributions from $^{87}$Rb, hyperfine-selective excitation and optical pumping can affect the measured spectra. 
We label the states $|1\rangle=5S_{1/2}$, $|2\rangle=5P_{3/2}$, $|3\rangle=5D_{5/2}$, and $|4\rangle=6P_{3/2}$ and derive a system of equations for the density-matrix elements of the four-level driven system (see, Appendix~\ref{app:obe} and Ref.~\cite{Souza2022} for details). With the population-conserving $3\leftrightarrow4$ exchange in the population equations, we solve the steady-state problem independently for each longitudinal velocity class in the rotating-wave approximation using the following values for the decay parameters:
\begin{equation}
\begin{aligned}
\Gamma_{22}/2\pi&=6.06~\mathrm{MHz}, &
\Gamma_{33}/2\pi&=0.66~\mathrm{MHz},\\
\Gamma_{44}/2\pi&=1.30~\mathrm{MHz},
\end{aligned}
\end{equation}
with $\Gamma_{32}=0.65\Gamma_{33}$, $\Gamma_{34}=0.35\Gamma_{33}$, and $\Gamma_{41}=\Gamma_{44}$, and the wavelengths used for Doppler shifts are 780, 776, 5300, and 420~nm. 

%MK
All four fields, including the two pump fields (780 and 776~nm), the generated IR field (5300~nm), and the CBL field (420~nm) are taken to propagate in the positive $z$ direction, with $k_{ij}=2\pi/\lambda_{ij}>0$. The laboratory-frame detuning is defined as $\delta_{ij}=\omega_{ij}-\omega_{ij}^{(0)}$, and the velocity-dependent detuning is $\delta_{ij}(v)=\delta_{ij}-k_{ij}v$. Energy conservation and phase matching in the FWM process impose the relations $\delta_{14}=\delta_{12}+\delta_{23}-\delta_{34}$ and $k_{14}\simeq k_{12}+k_{23}-k_{34}$, respectively. The calculated spectra are presented as functions of the upper-pump detuning $\Delta\equiv\delta_{23}$.

Unless explicitly stated otherwise, $\delta_{12}=\delta_{34}=0$, the 776-nm detuning $\delta_{23}$ is scanned, and $\delta_{14}=\delta_{12}+\delta_{23}-\delta_{34}$. A small $\Omega_{34}=1$~rad/s seed is retained as in Ref.~\cite{Souza2022}, and in the local steady-state calculations $\Omega_{14}=0$ is used, while in the propagation calculation the generated blue field evolves self-consistently from the boundary condition $\Omega_{14}(0)=0$.

\subsection{Doppler average and control observables}
For a one-dimensional Maxwell distribution
\begin{equation}
f(v)=\frac{1}{\sqrt{2\pi}\sigma_v}\exp\!\left[-\frac{v^2}{2\sigma_v^2}\right],\qquad
\sigma_v=\sqrt{\frac{k_BT}{m}},
\end{equation}
the coherent FWM amplitude, proportional to the
macroscopic nonlinear polarization, is
\begin{equation}
A(\Delta)=\int f(v)\sigma_{14}(v,\Delta)\,dv,
\label{eq:Afield}
\end{equation}
and the physical model observable is
\begin{equation}
S_{\rm coh}(\Delta)=|A(\Delta)|^2.
\label{eq:Scoh}
\end{equation}
We compare this quantity with the incoherent control $S_{\rm inc}$ 
\begin{align}
	S_{\rm inc}(\Delta)&=\int f(v)|\sigma_{14}(v,\Delta)|^2\,dv,
\end{align}
which 
adds the
individual intensities $|\sigma_{14}(v,\Delta)|^2$ of the velocity classes,
weighted by their thermal probabilities. Each velocity class therefore
contributes independently, and comparison with $S_{\rm coh}$ reveals the
effect of the cross terms produced by coherent field summation.
Further, the
stationary-atom control $S_{v=0}$,
\begin{align}
	S_{v=0}(\Delta)&=|\sigma_{14}(0,\Delta)|^2,
\end{align}
 retains only the zero-velocity class and
provides a Doppler-free reference for the homogeneous atomic response.

To distinguish the amplitude and phase contributions to the coherent
FWM response, we define 
\begin{equation}
	B(\Delta)=\int f(v)|\sigma_{14}(v,\Delta)|\,dv,
\end{equation}
which determines the phase-flattened response
$S_{\rm flat}(\Delta)=B^2(\Delta)$, obtained by neglecting the
relative phases of the velocity-resolved nonlinear amplitudes.
The coherent response can then be given as
\begin{equation}
	S_{\rm coh}(\Delta)=B^2(\Delta)C^2(\Delta),
\end{equation}
where
\begin{equation}
	C^2(\Delta)=\frac{|A(\Delta)|^2}{B^2(\Delta)}
\end{equation}
is the phase-coherence factor, defined for $B(\Delta)>0$.
The factor $0\leq C^2\leq 1$ characterizes the degree of phase
cancellation between contributions from different velocity classes,
with unity corresponding to complete phase alignment.
Note, that a reduction of phase cancellation can therefore lead to
the formation of a spectral maximum in $S_{\rm coh}$ even when $S_{\rm flat}(\Delta)$ has a minimum.

The quantity $F$, defined by
\begin{align}
	F(\Delta)&=\int f(v)\rho_{33}(v,\Delta)\,dv.
\end{align}
measures the velocity-averaged population of the excited
state $|3\rangle=5D_{5/2}$.
For a spontaneous decay channel
$|3\rangle\rightarrow|j\rangle$, the local photon-emission rate is
proportional to $\Gamma_{3j}\rho_{33}$, and therefore, apart from constant branching-ratio and detection-efficiency factors, $F$ has the same detuning
dependence as fluorescence signal. 
Comparing $F$, $S_{\rm inc}$, and $S_{v=0}$ with
$S_{\rm coh}$ consequently distinguishes spectral features associated with
excited-state population from those created by phase-sensitive summation of
$\sigma_{14}$ across the Doppler distribution.

Writing the coherent FWM field, Eq.~\eqref{eq:Afield}, as  $A=|A|e^{i\phi_A}$, we project each velocity-class contribution onto the phase of the final macroscopic field,
\begin{align}
c_{\parallel}(v,\Delta)&=\mathrm{Re}\!\left[f(v)\sigma_{14}(v,\Delta)e^{-i\phi_A}\right],\\
c_{\perp}(v,\Delta)&=\mathrm{Im}\!\left[f(v)\sigma_{14}(v,\Delta)e^{-i\phi_A}\right].
\end{align}
The quantity $f(v)\sigma_{14}(v,\Delta)$ represents the
coherence density per unit velocity. For a velocity bin of
width $\Delta v$, the corresponding complex contribution is
$C_j\simeq f(v_j)\sigma_{14}(v_j,\Delta)\Delta v$.
We present in the left-hand panels of Fig.~\ref{fig:velocity} the
normalized projections $\Delta v\,c_{\parallel,\perp}/|A|$
with respect to the phase of the total coherent amplitude $A$.
The dashed curve coincides with the parallel projection
to numerical accuracy.

The coherence $\sigma_{14}$ determines the nonlinear
polarization at the generated-field frequency.
Since the present model accounts for saturation and
strong-field effects, the nonlinear response cannot
generally be described by a perturbative third-order
susceptibility $\chi^{(3)}$.
The real and imaginary parts of the Doppler-averaged
coherence before phase projection are presented in
Supplement 1.
To show how the macroscopic field is assembled from different atomic
velocities, we define the cumulative projected field
\begin{equation}
P(V;\Delta)=\frac{1}{|A|}\mathrm{Re}\!\left[e^{-i\phi_A}\int_{-V_{\max}}^V f(v)\sigma_{14}(v,\Delta)\,dv\right].
\label{eq:PV}
\end{equation}
For each upper cutoff $V$, the integral contains the contributions of all
velocity classes from $-V_{\max}$ to $V$. The factor $e^{-i\phi_A}$ rotates
the final field direction onto the positive real axis, and the real part
selects the component parallel to that field. Division by $|A|$ expresses
the accumulated contribution in units of the final macroscopic amplitude,
so $P(V_{\max})=1$ when $A$ is evaluated on the same finite domain and $A\ne0$. 
The partial integral retains the relative phases of the
velocity-class contributions.
An increasing segment of $P$ identifies velocity
classes that contribute constructively to the final field, whereas a
decreasing segment identifies destructive contributions. Values above
unity mean that the partial field is larger than the final result and is
subsequently reduced by cancellation; a sign reversal means that the
partial field points opposite to the phase of the final field.

\section{Results}

The coherent calculated spectra below use the Doppler integral defined in Sec.~3. The numerical solution, convergence tests, and peak-persistence procedure are described in Supplement 1.

\begin{figure}[t]
	\centering
	\includegraphics[width=\linewidth]{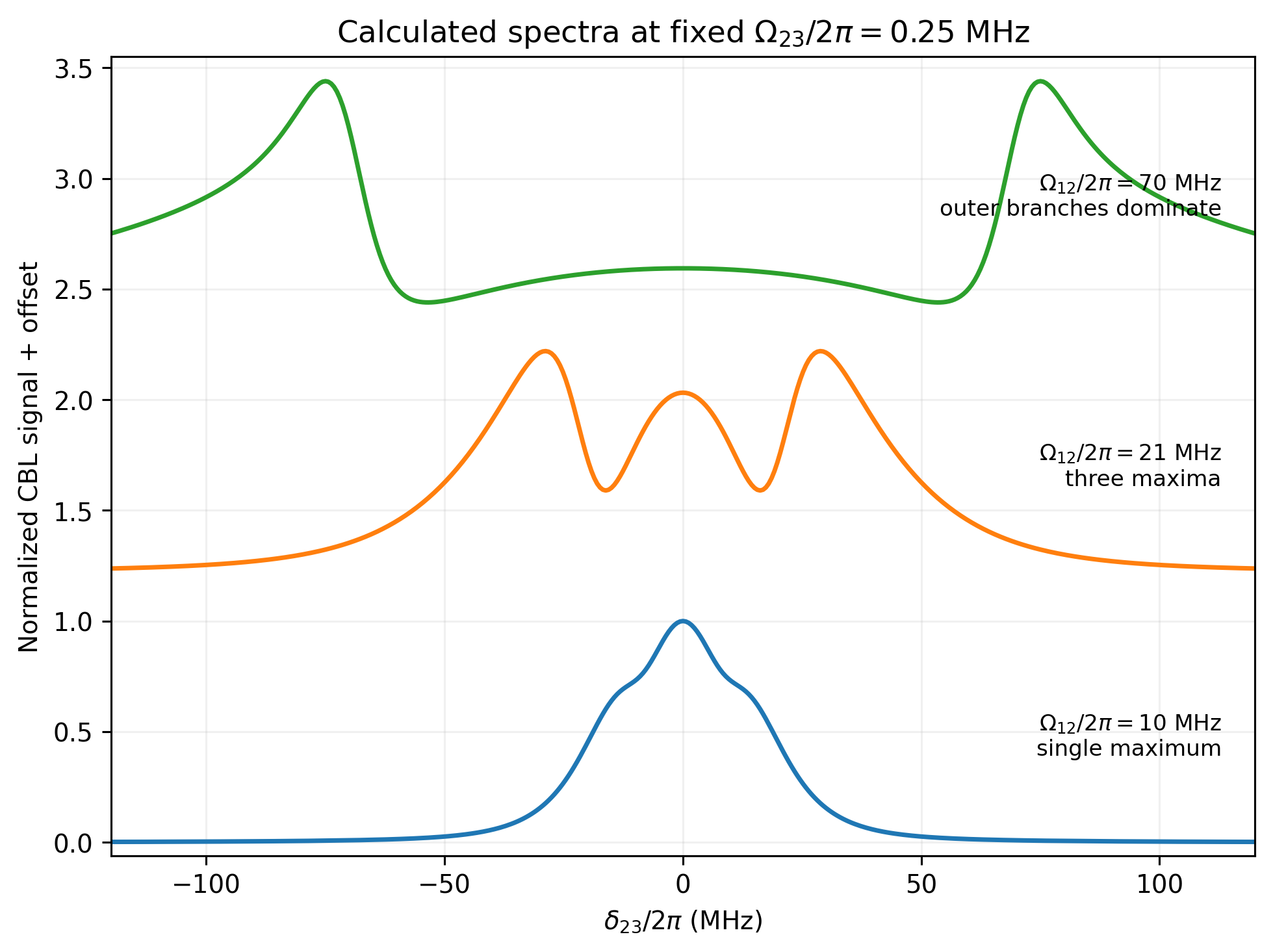}
	\caption{Calculated CBL spectra at fixed $\Omega_{23}/2\pi=0.25$~MHz for increasing 780-nm coupling. The spectra illustrate the change from one peak to three peaks and then to an outer-branch-dominated form. 
	No hyperfine structure is included in the model.
	For resonant excitation of the lower transition
	($\delta_{12}=0$), the calculated spectra are symmetric.
	Each curve is normalized to its own maximum and vertically offset.}
	\label{fig:sequence}
\end{figure}
At fixed $\Omega_{23}/2\pi=0.25$~MHz, increasing the 780-nm coupling changes the shape of the generated CBL spectrum in a characteristic way. At low coupling there is one central peak. Near $\Omega_{12}/2\pi\simeq12$~MHz, two side peaks appear while the central peak remains. As shown in Fig.~\ref{fig:sequence}, with further increase of the 780-nm intensity, the side peaks become progressively stronger and eventually dominate the spectrum. Since $\Omega_{12}\propto\sqrt{I_{780}}$, increasing the 780-nm intensity therefore produces the sequence
\begin{equation}
\text{single peak}\;\rightarrow\;\text{three peaks}\;\rightarrow\;\text{outer-branch dominated}.
\label{eq:sequence}
\end{equation}

\begin{figure*}[t]
	\centering
	\includegraphics[width=.92\textwidth]{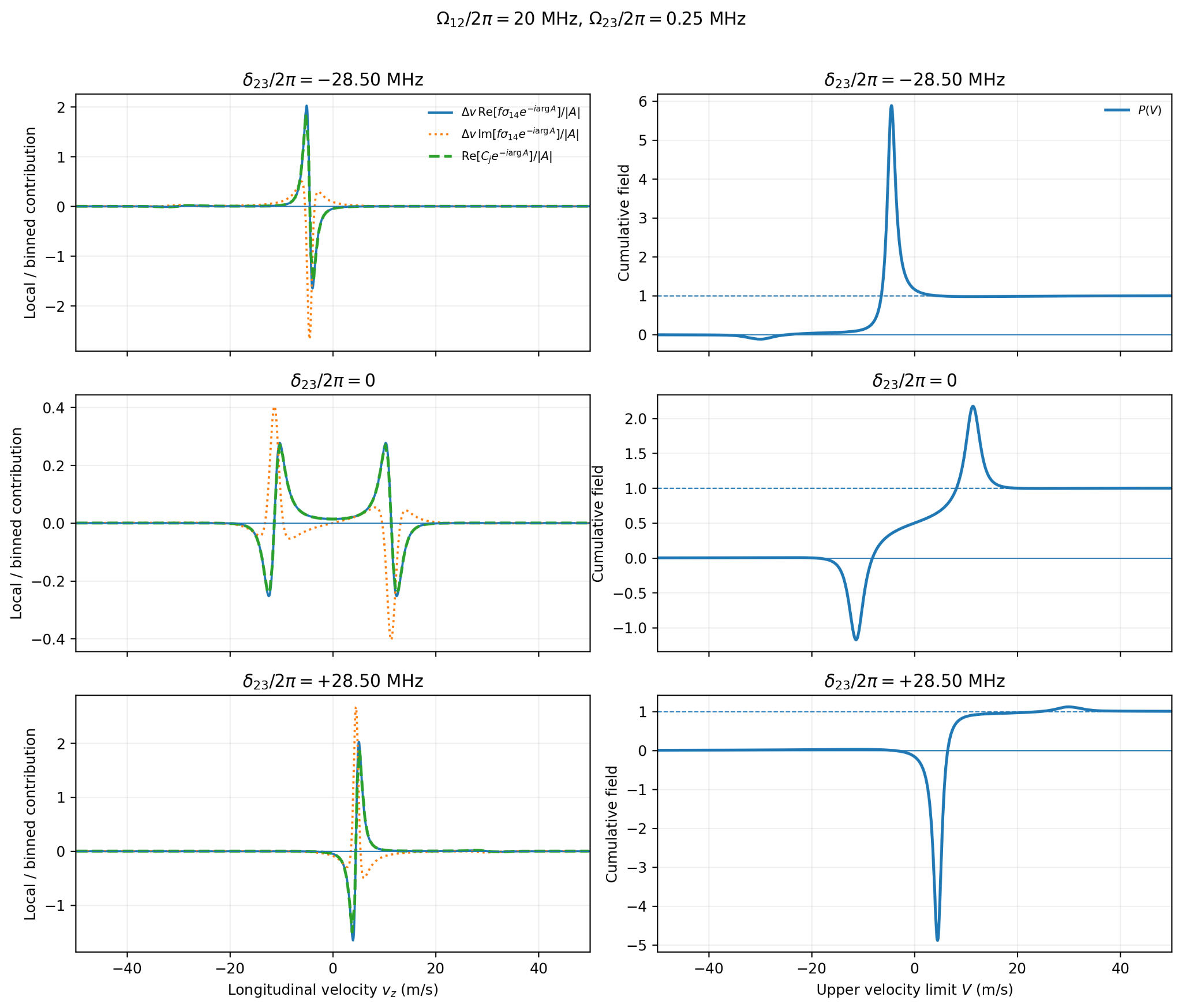}
	\caption{Velocity-class construction of a three-peak spectrum at $\Omega_{12}/2\pi=20$~MHz and $\Omega_{23}/2\pi=0.25$~MHz. The local projected contributions and cumulative field $P(V)$ show that the final CBL amplitude is produced by strong constructive and destructive addition across the Doppler distribution rather than by one isolated velocity class. Values of $P(V)$ exceeding unity quantify the field that is subsequently cancelled by other velocity groups.}
	\label{fig:velocity}
\end{figure*}
\begin{figure*}[t]
	\centering
	\includegraphics[width=.92\textwidth]{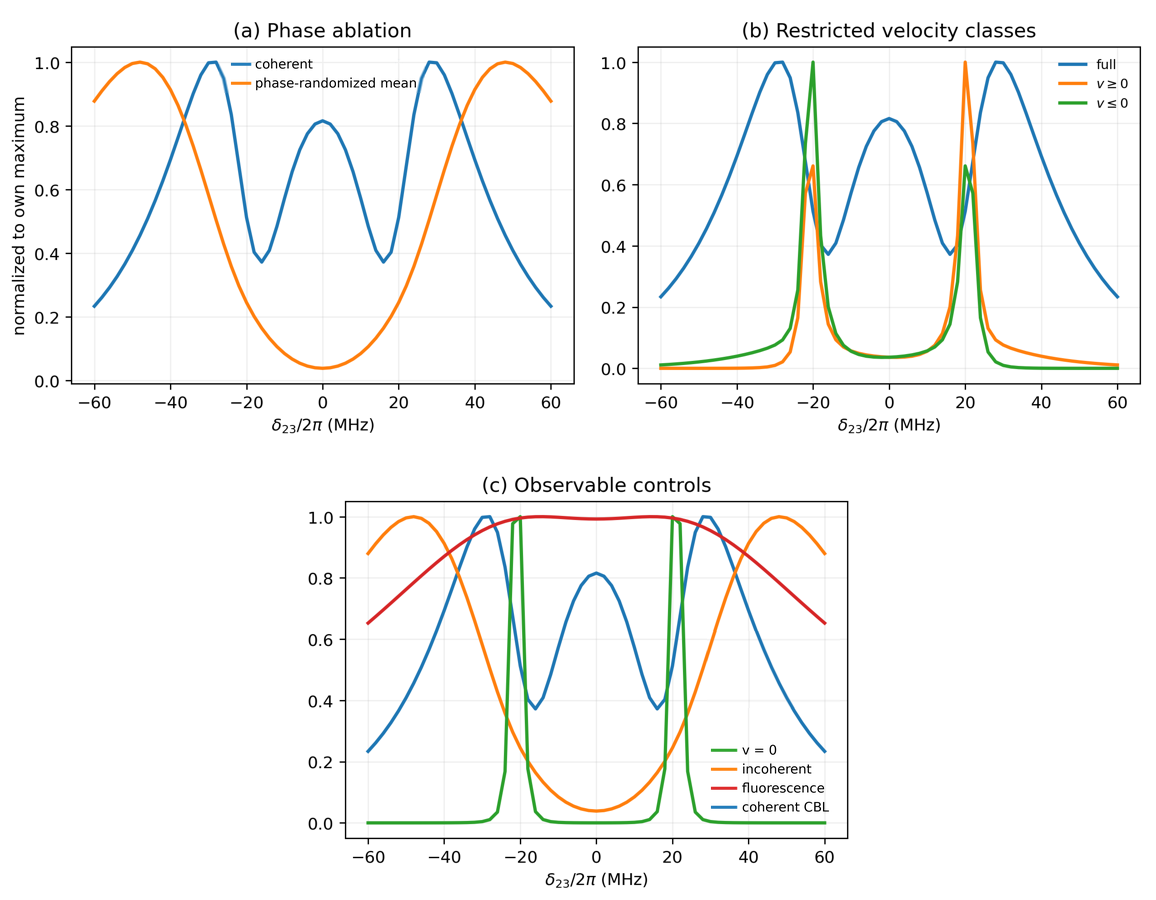}
	\caption{The combined results for the three-peak regime at $(\Omega_{12},\Omega_{23})/2\pi=(21,0.25)$~MHz ($N_v=12001$). The full coherent Doppler sum contains the central peak, whereas stationary-atom, incoherent-sum, restricted-velocity, and phase-destroyed calculations do not. The comparison therefore shows that the additional peak requires the organized phase relation among velocity-resolved nonlinear amplitudes; it is not a third stationary-atom dressed resonance. Curves are normalized independently when spectral morphology is compared.}
	\label{fig:controls}
\end{figure*}

The next question is why the additional peaks appear. 
To identify how the different Doppler classes build the observed spectral peaks,
we calculated the phase-projected velocity contributions
$c_{\parallel}(v,\Delta)$ and $c_{\perp}(v,\Delta)$, together with the cumulative
projected field $P(V;\Delta)$, using Eqs.~\ref{eq:PV} and the preceding definitions.
The results for the central and side peaks of a representative three-peak
spectrum are shown in Fig.~\ref{fig:velocity}. 
The velocity decomposition is calculated for
$\Omega_{12}/2\pi=20$~MHz, slightly below the value of
21~MHz used in Figs.~\ref{fig:sequence} and \ref{fig:controls}.
In all three cases, the cumulative
field exhibits large excursions before reaching its final value $P=1$, demonstrating
substantial constructive and destructive addition between different velocity
classes. The observed spectral peaks are therefore not produced by isolated
resonant velocity groups, but arise as coherent residuals of much larger
phase-dependent contributions distributed across the Doppler profile.

These results identify the organized velocity-dependent phase as the key physical
mechanism responsible for the additional central peak. To test this conclusion,
we calculated several control spectra from the same velocity-dependent coherence
$\sigma_{14}(v,\Delta)$. Using Eqs.~\ref{eq:Scoh} and the corresponding control
observables defined in Sec.~3, we compare the full coherent Doppler sum with the
stationary-atom response, the incoherent velocity sum, restricted velocity
intervals, and spectra obtained after modifying the velocity-dependent phase. The
results are shown in Fig.~\ref{fig:controls}. The stationary-atom response and the
incoherent velocity sum are both doublet-like and do not contain the additional
central peak.
The central peak also disappears if only positive or only negative velocity classes are retained, if the contributing velocity interval is restricted, or if the velocity-dependent phase is smoothed or randomized while the amplitude envelope is kept. Only the full coherent velocity sum reproduces the central peak. 
The combined results demonstrate that phase-organized interference among Doppler classes is
the mechanism that creates the additional central peak and changes the spectral
topology of the coherent FWM response.

The Doppler-width dependence supports this interpretation: at $(\Omega_{12},\Omega_{23})/2\pi=(20,0.25)$~MHz the central maximum is absent in the stationary-atom limit but persists for nonzero velocity widths from 0.1 to twice the thermal width in the calculated examples, with the other parameters fixed (Supplement 1).

\begin{figure*}[t]
\centering
\includegraphics[width=\textwidth]{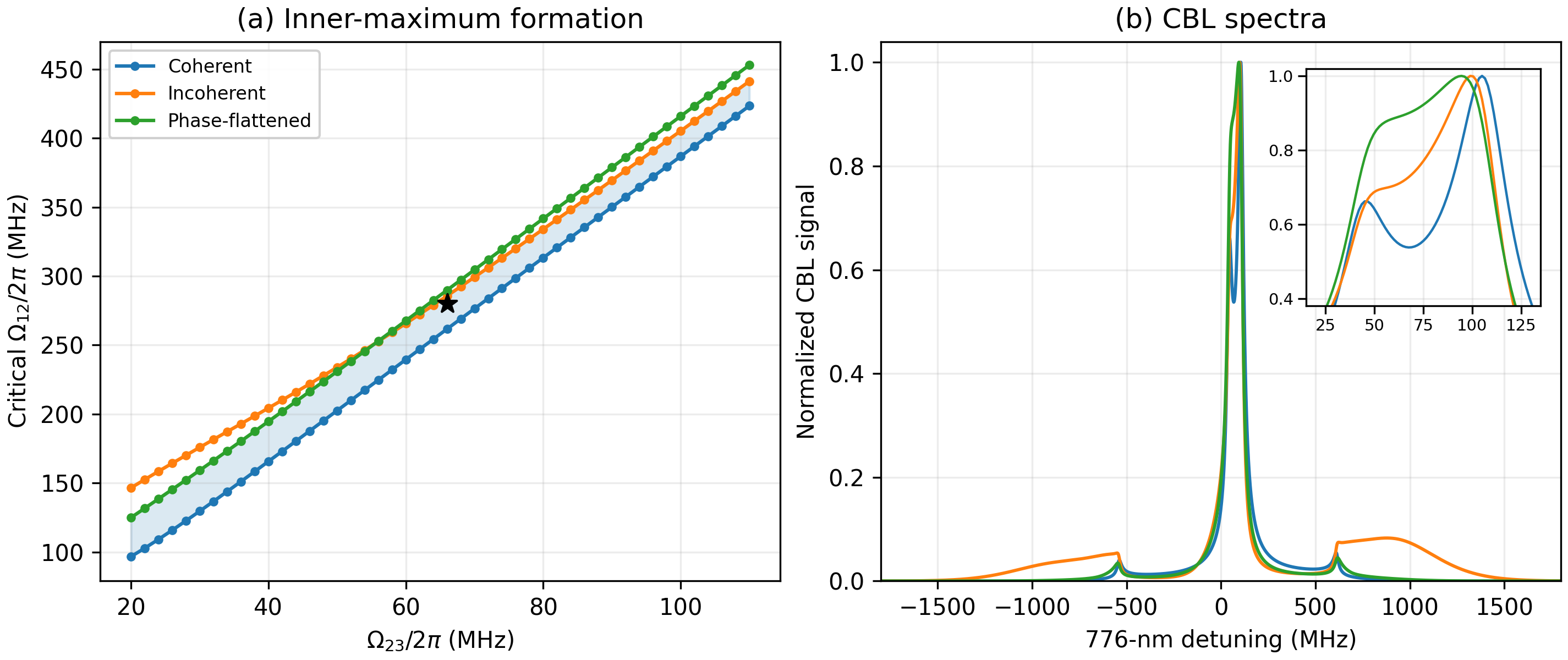}
\caption{(a) Onset of the second inner maximum at $\delta_{12}/2\pi=-92$~MHz with the weak IR seed. The shaded region indicates the range of pump couplings in which the additional inner maximum appears only in the coherent spectrum. The star indicates the parameters used in panel (b). (b) Independently normalized complete local spectra at $(\Omega_{12},\Omega_{23})/2\pi=(280,66)$~MHz over the displayed spectral region; inset resolves the inner maxima.}
\label{fig:boundary}
\end{figure*}

At the experimental lower-pump detuning $\delta_{12}/2\pi=-92$~MHz, where the zero-detuning symmetry is broken even in the absence of hyperfine structure. 
The relevant transition can now be the formation of a second inner maximum, not just a single central peak. 
Based on the two-dimensional parameter map presented in
Supplement 1, we investigate in more detail the conditions
under which the additional inner maximum appears.
The onset of the additional maximum is determined by
the conditions 
$\partial S/\partial\Delta=\partial^2 S/\partial\Delta^2=0$.
In the weak-IR-seed model, Fig.~\ref{fig:boundary} shows the corresponding critical lower-pump coupling for the coherent, incoherent and phase-flattened responses. The shaded interval is the region where the second inner maximum exists only in the coherent response. 
At $\Omega_{23}/2\pi=66$~MHz the coherent and incoherent thresholds are approximately 262 and 286~MHz, respectively---the reduction decreases from approximately 50 to 18~MHz over the upper-pump range shown. 
At $(\Omega_{12},\Omega_{23})/2\pi=(280,66)$~MHz, the additional inner maximum near $+46$~MHz is absent from both controls. The stationary-atom, restricted-velocity and phase-randomized spectra at these couplings are presented in Supplement 1. 
Thus, we conclude, that coherent Doppler-class interference
not only modifies the spectral shape but also reduces the pump
coupling strength required for the formation of additional
spectral maxima.

At larger pump Rabi frequencies, the model develops additional inner and outer peaks. We next
examine whether this spectral structure persists when the nonlinear fields are
allowed to build up and propagate through the vapor rather than being evaluated
only from the local steady-state response. For this purpose, the coupled
Maxwell--Bloch equations are solved self-consistently along the 1-cm interaction
region, with no applied 420-nm field at the cell entrance,
$\Omega_{14}(0)=0$. At the representative input
$(\Omega_{12},\Omega_{23})/2\pi=(250,80)$~MHz, an inner pair first appears near
$\pm75$~MHz and shifts to approximately $\pm160$~MHz during propagation, while
additional outer peaks also develop. Thus the multipeak structure can persist under self-consistent propagation, although the peak positions and relative weights are modified by the longitudinal evolution of the fields.

\subsection{Comparison with the experiment}

The measured CBL spectra at fixed $P_{780}$ and varying
$P_{776}$ are presented in Supplement 1. 
As the 776-nm power is increased at fixed $P_{780}=22.8$~mW, a weak or incompletely resolved spectrum develops a three-feature region and then becomes dominated by the outer components. In the complementary scan at fixed $P_{776}=9.5$~mW, around $P_{780}=3.5$--$4$~mW two inner components are resolved in addition to a red-detuned outer branch. Then, we compare the scan with an effective local four-level model.

For the comparison we set an effective IR coupling and use the parameter set throughout the power scan, $\Omega_{12}/2\pi=129.30$~MHz, $\Omega_{23}/2\pi=20.92\sqrt{P_{776}/(0.25~\mathrm{mW})}$~MHz and $\Omega_{34}/2\pi=32.55$~MHz, with $\Omega_{14}=0$, $T=400$~K and the measured lower-pump lock detuning $\delta_{12}/2\pi=-92$~MHz. The IR detuning is motivated by the Doppler resonance condition, $\delta_{34}=d_0+\kappa\delta_{23}$, with $d_0/2\pi=-18.58$~MHz and $\kappa=0.07822$. A common displayed frequency offset of $+108.27$~MHz is applied to $\delta_{23}/2\pi$ after evaluating the IR detuning. A velocity class near bare two-photon resonance has $v\simeq(\delta_{12}+\delta_{23})/(k_{12}+k_{23})$. Requiring approximate IR resonance for that class gives $\delta_{34}\simeq k_{34}v$ and hence $\kappa\simeq k_{34}/(k_{12}+k_{23})\simeq0.0743$ for an IR wavelength of 5300~nm, close to the fitted slope. 

\begin{figure*}[t]
\centering
\includegraphics[width=.84\textwidth]{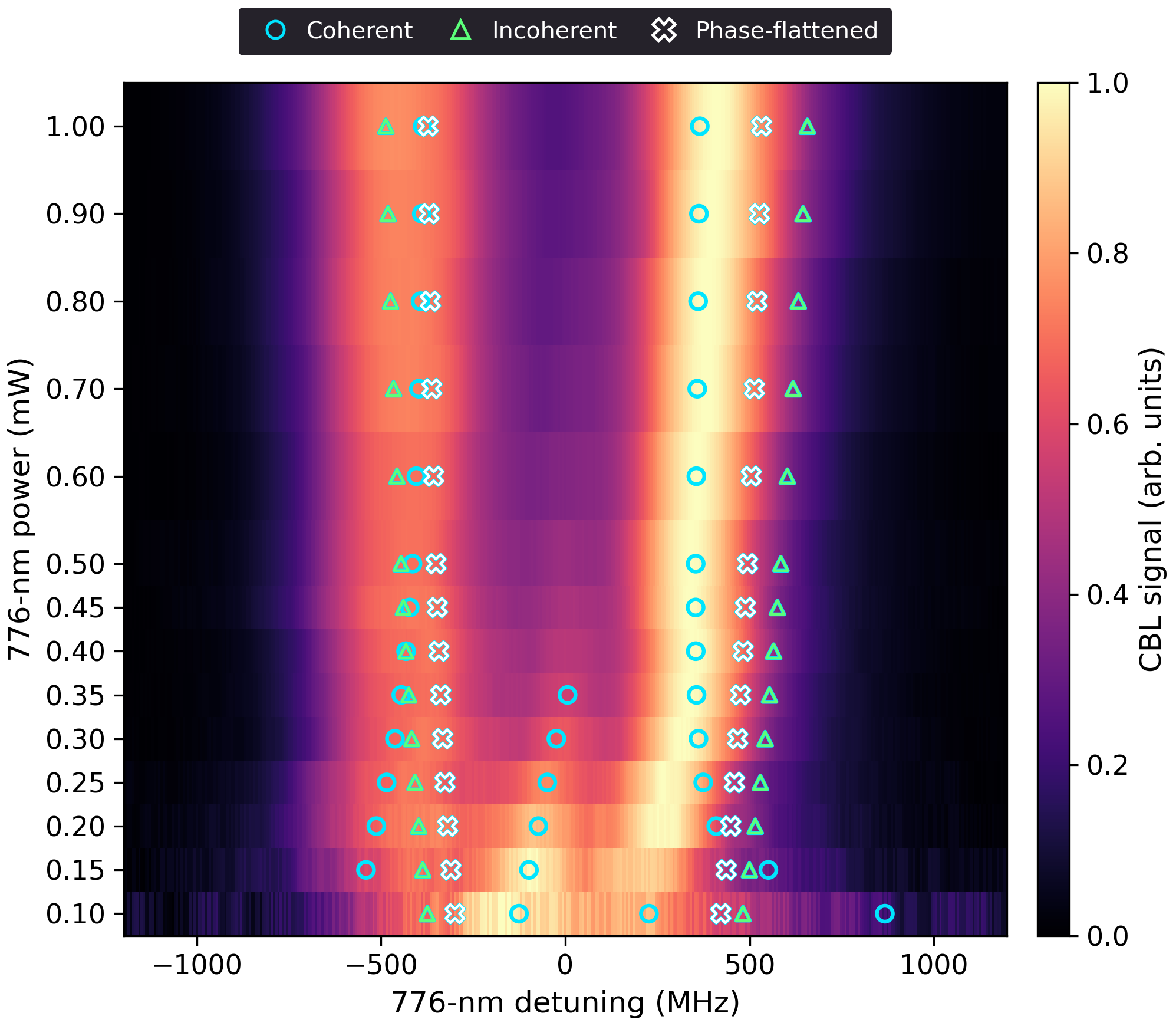}
\caption{Measured CBL signal at fixed $P_{780}=22.8$~mW, independently normalized at each 776-nm power (color). Symbols mark calculated maxima of the coherent, incoherent and phase-flattened responses at identical effective parameters. }
\label{fig:exp780}
\end{figure*}

In Fig.~\ref{fig:exp780}, the coherent model reproduces the principal transition from three to two peaks over the comparison interval (0.1--1.~mW). 
Importantly, notice, that both phase-insensitive responses, the incoherent and phase-flattened spectra lack the intermediate maximum at these same model parameters. 
The root-mean-square deviations between the calculated and
measured peak positions and adjacent peak separations are
approximately 57 and 82~MHz, respectively.
The corresponding deviation in normalized peak amplitudes is 0.37.
Thus, the observed power-dependent spectral restructuring is 
consistent with the formation of additional spectral maxima
through coherent Doppler-class interference.
Further calculated spectra and the dependence on the Doppler
width are presented in Supplement 1.

\section{Discussion and outlook}

The central result is that coherent Doppler-class interference can change the topology of a generated four-wave-mixing spectrum---creating or suppressing peaks---even when no corresponding three-resonance structure exists in the stationary-atom response. 
The interference-induced three-peak structure does not require a new Mollow-like or Autler--Townes triplet. Within the minimal four-level cycle, the topology change follows from the phase organization of the velocity-resolved nonlinear polarization. The stationary-atom, incoherent-sum, restricted-velocity, and phase-randomization controls establish that this phase organization is sufficient to produce the additional central peak.

A second result concerns the threshold of additional inner-maximum formation at larger pump couplings.
Coherent Doppler summation reduces the pump coupling strength
required for the formation of the additional peaks compared
with the incoherent and phase-flattened responses.
The self-consistent propagation calculation also shows that longitudinal field evolution can modify the peak positions and relative amplitudes substantially. 
The power-dependent spectral evolution observed experimentally
is consistent with the proposed interference mechanism.

A full quantitative comparison with the experiment will require extending the
present model to include the crossover-locked hyperfine and Zeeman structure,
isotope contributions, optical pumping and transit relaxation, together with the
measured longitudinal pump depletion and transverse beam profiles. These effects
can modify the detailed peak positions and relative amplitudes. In particular, the $^{87}$Rb isotope, which constitutes approximately 28\% of natural rubidium, can contribute at different detunings because of isotope shifts and its distinct hyperfine structure. Additional FWM pathways may thus modify the measured peak positions and relative amplitudes. 
The influence of these effects on the CBL spectral structure will be
the subject of our future investigations.
However, the main physical
conclusion remains the same---coherent phase organization across Doppler
classes is sufficient to reshape the generated
FWM spectrum and even to create additional spectral maxima.

A quantitative comparison should therefore proceed in a controlled order. 
First, the effective lower transition should be replaced by the actual crossover-locked hyperfine and Zeeman manifold using the measured circular polarization and natural isotope abundances. Second, optical pumping and transit relaxation should be included so that the relative strengths of the competing pathways are calculated rather than represented by an effective broadening. Third, the resulting multilevel model should be propagated using the measured longitudinal pump depletion and transverse pump profiles. 

Even before a complete multilevel description is available, the present mechanism has practical implications. Because the number, positions, and relative weights of the generated peaks depend on the phase-organized velocity classes, the CBL spectrum provides a sensitive readout of velocity-selective coherence, pump detuning, and intensity. Conversely, control of pump powers, detunings, polarization, and the participating velocity classes offers a route to engineering the spectral structure of directional frequency-converted light in hot-vapor nonlinear optics.

In summary, this work identifies a mechanism by which a macroscopic nonlinear field can acquire or lose spectral peaks through coherent interference among Doppler classes. The result is a change in spectral topology of the generated FWM field, not a new stationary-atom triplet. The experiment demonstrates a related power-driven tendency, and the effective local comparison provides qualitative support without a unique microscopic assignment.
\appendix
\section{Four-level Hamiltonian, density-matrix equations, and physical parameters}
\label{app:obe}

\paragraph{Implementation convention.}
The $3\leftrightarrow4$ population-transfer terms are implemented in population-conserving form, with stimulated/coherent exchange terms entering with opposite signs in $\dot\rho_{33}$ and $\dot\rho_{44}$. This is the form used for all calculations in this work; it also resolves an apparent typographical omission in the corresponding printed equation of Ref.~\cite{Souza2022}. In the coherence equations we use $\gamma_{43}\equiv\gamma_{34}$, since the stored coherence is $\sigma_{43}$ whereas the tabulated dephasing rate is labeled $\gamma_{34}$.

The dynamics follow
\begin{equation}
\dot{\rho}=-\frac{i}{\hbar}[H(v),\rho]+\sum_{\mu}\mathcal{D}[C_{\mu}]\rho,
\end{equation}
where
\begin{equation}
\mathcal{D}[C]\rho=C\rho C^{\dagger}-\frac{1}{2}\left\{C^{\dagger}C,\rho\right\}.
\end{equation}
In the ordered basis $\{|1\rangle,|2\rangle,|3\rangle,|4\rangle\}$,
\begin{align}
H(v)={}&\hbar\delta_{12}(v)|2\rangle\langle2|+\hbar[\delta_{12}(v)+\delta_{23}(v)]|3\rangle\langle3|\notag\\
&+\hbar\delta_{14}(v)|4\rangle\langle4|-\hbar\bigl(\Omega_{12}|1\rangle\langle2|+\Omega_{23}|2\rangle\langle3|\notag\\
&\hspace{12mm}+\Omega_{34}|3\rangle\langle4|+\Omega_{14}|1\rangle\langle4|+\mathrm{H.c.}\bigr).
\end{align}
The closed-loop detunings obey $\delta_{14}(v)=\delta_{12}(v)+\delta_{23}(v)-\delta_{34}(v)$. The collapse operators are
\begin{align}
C_{2\to1}&=\sqrt{\Gamma_{22}}\,|1\rangle\langle2|,&
C_{3\to2}&=\sqrt{\Gamma_{32}}\,|2\rangle\langle3|,\notag\\
C_{3\to4}&=\sqrt{\Gamma_{34}}\,|4\rangle\langle3|,&
C_{4\to1}&=\sqrt{\Gamma_{41}}\,|1\rangle\langle4|.
\end{align}

For a velocity class $v$, the population equations are
\begingroup\small
\begin{align}
\dot\rho_{11}={}&-i\Omega_{12}\sigma_{12}+i\Omega_{12}\sigma_{21}-i\Omega_{14}\sigma_{14}+i\Omega_{14}\sigma_{41}+\Gamma_{22}\rho_{22}+\Gamma_{41}\rho_{44},\\
\dot\rho_{22}={}&i\Omega_{12}\sigma_{12}-i\Omega_{12}\sigma_{21}-i\Omega_{23}\sigma_{23}+i\Omega_{23}\sigma_{32}-\Gamma_{22}\rho_{22}+\Gamma_{32}\rho_{33},\\
\dot\rho_{33}={}&i\Omega_{23}\sigma_{23}-i\Omega_{23}\sigma_{32}-i\Omega_{34}\sigma_{34}+i\Omega_{34}\sigma_{43}-(\Gamma_{32}+\Gamma_{34})\rho_{33},\\
\dot\rho_{44}={}&i\Omega_{34}\sigma_{34}-i\Omega_{34}\sigma_{43}+i\Omega_{14}\sigma_{14}-i\Omega_{14}\sigma_{41}+\Gamma_{34}\rho_{33}-\Gamma_{41}\rho_{44}.
\end{align}
\endgroup
with $\rho_{11}+\rho_{22}+\rho_{33}+\rho_{44}=1$. The independent coherence equations are
\begingroup\small
\begin{align}
\dot\sigma_{12}={}&(i\delta_{12}(v)-\gamma_{12})\sigma_{12}+i\Omega_{14}\sigma_{42}-i\Omega_{23}\sigma_{13}+i\Omega_{12}(\rho_{22}-\rho_{11}),\\
\dot\sigma_{23}={}&(i\delta_{23}(v)-\gamma_{23})\sigma_{23}+i\Omega_{12}\sigma_{13}-i\Omega_{34}\sigma_{24}+i\Omega_{23}(\rho_{33}-\rho_{22}),\\
\dot\sigma_{14}={}&(i\delta_{14}(v)-\gamma_{14})\sigma_{14}+i\Omega_{12}\sigma_{24}-i\Omega_{34}\sigma_{13}+i\Omega_{14}(\rho_{44}-\rho_{11}),\\
\dot\sigma_{43}={}&(i\delta_{34}(v)-\gamma_{43})\sigma_{43}+i\Omega_{14}\sigma_{13}-i\Omega_{23}\sigma_{42}+i\Omega_{34}(\rho_{33}-\rho_{44}),\\
\dot\sigma_{13}={}&[i(\delta_{12}+\delta_{23}-(k_{12}+k_{23})v)-\gamma_{13}]\sigma_{13}+i\Omega_{12}\sigma_{23}+i\Omega_{14}\sigma_{43}-i\Omega_{23}\sigma_{12}-i\Omega_{34}\sigma_{14},\\
\dot\sigma_{24}={}&[i(\delta_{14}-\delta_{12}-(k_{14}-k_{12})v)-\gamma_{24}]\sigma_{24}+i\Omega_{12}\sigma_{14}+i\Omega_{23}\sigma_{34}-i\Omega_{14}\sigma_{21}-i\Omega_{34}\sigma_{23}.
\end{align}
\endgroup
The coherence decay rates are $\gamma_{12}=\Gamma_{22}/2$, $\gamma_{23}=(\Gamma_{33}+\Gamma_{22})/2$, $\gamma_{43}=(\Gamma_{33}+\Gamma_{44})/2$, $\gamma_{14}=\Gamma_{44}/2$, $\gamma_{13}=\Gamma_{33}/2$, and $\gamma_{24}=(\Gamma_{44}+\Gamma_{22})/2$.

\begin{table*}[t]
\centering
\caption{Physical parameters and baseline assumptions of the four-level model. Numerical-resolution settings are given in Supplement 1.}
\label{tab:physical}
\begin{tabular}{>{\raggedright\arraybackslash}p{0.18\textwidth} >{\raggedright\arraybackslash}p{0.76\textwidth}}
\toprule
Category & Parameters\\
\midrule
Atomic/optical & $\lambda_{12}=780$~nm, $\lambda_{23}=776$~nm, $\lambda_{34}=5300$~nm, $\lambda_{14}=420$~nm; $m_{^{85}\mathrm{Rb}}=1.4099931\times10^{-25}$~kg.\\
Relaxation & $\Gamma_{22}/2\pi=6.06$~MHz, $\Gamma_{33}/2\pi=0.66$~MHz, $\Gamma_{44}/2\pi=1.30$~MHz; $\Gamma_{32}=0.65\Gamma_{33}$, $\Gamma_{34}=0.35\Gamma_{33}$, $\Gamma_{41}=\Gamma_{44}$; $\gamma_{43}\equiv\gamma_{34}=(\Gamma_{33}+\Gamma_{44})/2$.\\
Baseline model & $T=400$~K, $\Omega_{34}=1$~rad\,s$^{-1}$, $\Omega_{14}=0$, $\delta_{12}=\delta_{34}=0$, and $\delta_{14}=\delta_{12}+\delta_{23}-\delta_{34}$.\\
\bottomrule
\end{tabular}
\end{table*}

\section{Self-consistent field propagation}
\label{app:propagation}
For the propagation calculations at larger pump Rabi frequencies, the Doppler-averaged coherences are coupled to one-dimensional slowly varying field envelopes,
\begin{align}
\frac{d\Omega_{12}}{dz}&=-i\eta_{12}\bar{\sigma}_{12},&
\frac{d\Omega_{23}}{dz}&=-i\eta_{23}\bar{\sigma}_{23},\\
\frac{d\Omega_{34}}{dz}&=-i\eta_{34}\bar{\sigma}_{43},&
\frac{d\Omega_{14}}{dz}&=-i\eta_{14}\bar{\sigma}_{14}.
\end{align}
The generated-field boundary conditions are $\Omega_{14}(0)=0$ and $\Omega_{34}(0)=1$~rad\,s$^{-1}$. For the propagation calculation at the representative input given in Sec.~4, the effective 780-nm coefficient is calibrated to the total measured $22.8\rightarrow2.8$~mW transmission over the 1-cm interaction length. 
The remaining coupling coefficients are scaled consistently with $\eta_{ij}\propto\omega_{ij}|d_{ij}|^2$.

\section{Experimental power-to-Rabi estimate}
\label{app:rabi}
The model convention is
\begin{equation}
\Omega_{ij}=\frac{d_{ij}E_{ij}}{2\hbar}.
\end{equation}
For an elliptical Gaussian beam with full $1/e^2$ intensity diameters $D_x$ and $D_y$,
\begin{equation}
I_0=\frac{8P}{\pi D_xD_y},\qquad E_0=\sqrt{\frac{2I_0}{c\epsilon_0}}.
\end{equation}
For Gaussian profiles the profiler $4\sigma$ diameters correspond to the full $1/e^2$ diameters. 
For the non-Gaussian measured profiles, the peak intensity per unit power can instead be estimated from the background-subtracted pixel distribution. 
Reprocessing the original-labelled profile set and retaining the submitted effective dipole calibration gives conditional incident-power-scaled peak couplings of approximately $(316,18)$~MHz at the central plane and $(353,23)$~MHz at $z=+5$~mm, in units of $\Omega_{ij}/2\pi$, for the reference powers 22.8 and 0.25~mW. 
These estimates assume the corresponding focusing geometry and neglect attenuation.

\begin{backmatter}
\bmsection{Acknowledgment}
This work was supported by the HESC of Armenia under Grant 22IRF-06.

\bmsection{Disclosures}
The authors declare no conflicts of interest.

\bmsection{Data availability}
The data underlying the results presented in this paper are not publicly available but may be obtained from the corresponding author upon reasonable request.

\bmsection{Supplemental document}
See Supplement 1 for supporting content.
\end{backmatter}

\bibliography{bibl}
\end{document}